\documentclass[letterpaper]{article} 
\usepackage{cuted}
\usepackage{aaai2027}  
\usepackage[hyphens]{url}  
\usepackage{graphicx} 
\usepackage{natbib}  
\usepackage{caption} 
\usepackage{algorithm}
\usepackage{algorithmic}

\usepackage{newfloat}
\usepackage{listings}
\DeclareCaptionStyle{ruled}{labelfont=normalfont,labelsep=colon,strut=off} 
\floatstyle{ruled}
\newfloat{listing}{tb}{lst}{}
\floatname{listing}{Listing}

\usepackage{booktabs}
\usepackage{amsmath}
\usepackage[final,deletedmarkup=colored,commentmarkup=footnote]{changes}

\setdeletedmarkup{\textcolor{red}{#1}}
\setaddedmarkup{\textcolor{blue}{#1}}

\title{Editability Map-Guided Morphing for 4D Gaussian Head Avatar Stylization}
\author{
    Changmin Lee,
    Hyeonho Na,
    Kwan Yun,
    Junyong Noh
}
\affiliations{
    Visual Media Lab, KAIST\\
    \{changminlee, nahyeonho1023, yunandy, junyongnoh\}@kaist.ac.kr
}

\AddToHook{cmd/@maketitle/after}{%
\raisebox{5.1mm}[\height]{%
\begin{minipage}{\textwidth}
    \centering
    \includegraphics[width=\textwidth]{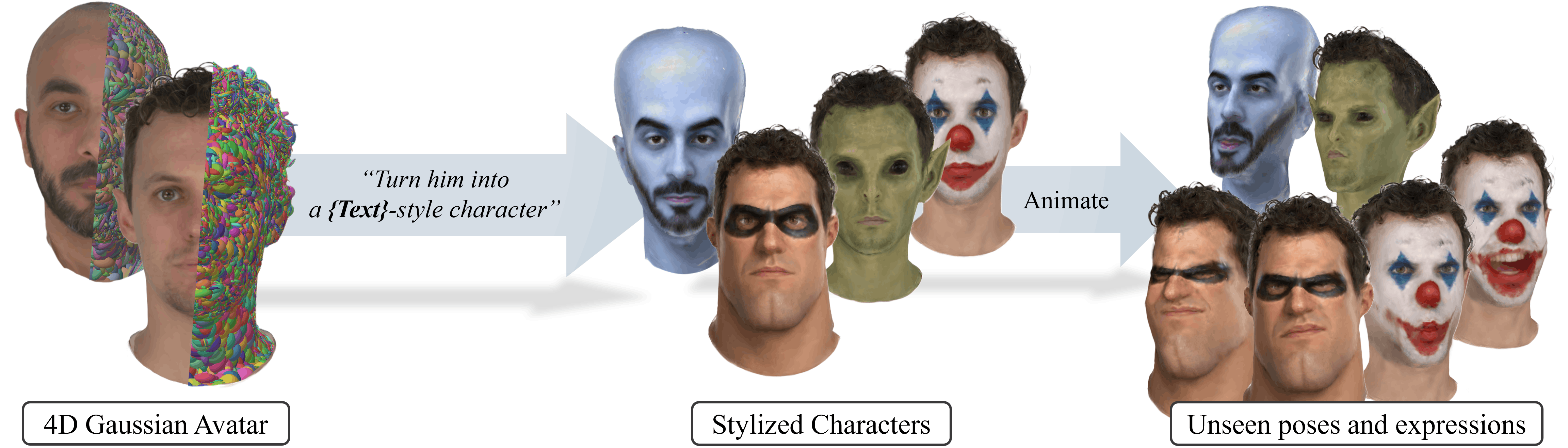}
    \captionof{figure}{
    Given a 4D Gaussian head avatar and a text prompt, our method produces
    diverse stylized characters with different facial proportions, overall
    head shapes, and appearances. The avatars maintain rendering quality
    under unseen poses and expressions.
    }
    \label{fig:teaser}
\end{minipage}%
}\par
\addvspace{16pt}%
}

\begin{document}

\maketitle

\begin{abstract}
Transforming animatable 4D Gaussian head avatars into target styles requires
modifying appearance and geometry while preserving the source identity and facial
motion. Existing methods using diffusion-edited renderings as supervision
struggle when stylization requires coordinated changes to the source avatar's
facial proportions, overall head shape, and silhouette. This difficulty arises because the edited views provide view-specific targets instead of a consistent 3D target shape before optimization. We propose \emph{Editability Map-Guided
Morphing}, which constructs target supervision from a stylized frontal image
and a corresponding textured mesh. The image captures detailed appearance,
while the mesh provides an explicit geometric reference and consistent
multi-view supervision. Per-Gaussian editability maps separately weight target
geometry, target appearance, and source preservation. We formulate an
animatability-preserving objective that maintains rendering quality under
unseen poses and expressions without animated-frame supervision. Experiments
on diverse target characters demonstrate improved target consistency and
animation stability over baselines.
\end{abstract}

\begin{links}
    \link{Project page}{https://iamchangminlee.github.io/emma/}
\end{links}

\section{Introduction}

\smallskip
Creating photorealistic and controllable head avatars is crucial for film production, gaming, telepresence, and AR/VR applications. Recent 4D Gaussian avatar methods build on 3D Gaussian Splatting (3DGS)~\cite{3DGS} to represent detailed facial appearance with explicit Gaussian primitives while supporting real-time rendering. These 4D Gaussian avatar methods couple the primitives with pose- and expression-dependent deformation to enable controllable facial animation~\cite{GaussianAvatars,HeadGaS,GaussianBlendshapes,HeadStudio}.

Beyond faithful reconstruction, avatars are increasingly used to portray users and performers as stylized characters. Avatar stylization enables this by transforming an existing avatar into a desired target character~\cite{StyleAvatar,AvatarStudio,GaussianAvatarEditor}. To remain useful as an animatable avatar after stylization, the stylized result must capture the target character's shape and appearance while preserving the source identity and retaining the existing pose and expression controls. In addition, rendering quality must remain stable across pose and expression changes.

One way to satisfy these requirements is to employ an iterative render-edit-update process supervised by diffusion-edited renderings~\cite{GaussianAvatarEditor}. This process effectively transfers the target character's appearance to the source avatar. At the same time, the process preserves the source avatar's original head structure represented as a deformable mesh. It also accounts for motion-induced occlusion and temporal variation to maintain rendering quality across animation states.

Despite these reported successes, 4D Gaussian head avatar stylization remains challenging when matching the target character's style requires both appearance transfer and coordinated geometry changes to the source avatar's facial proportions, overall head shape, and silhouette. Diffusion-edited renderings provide view-specific image targets but do not establish a single 3D target shape shared across viewpoints. Consequently, the resulting 3D geometry is determined indirectly through image-space optimization. During this optimization, the source avatar's deformable mesh remains unchanged, helping preserve the existing pose and expression controls. However, this constraint limits the extent to which the stylized head shape and silhouette can deviate from those of the source.

We propose \emph{Editability Map-Guided Morphing}, a method for character stylization of 4D Gaussian head avatars. As illustrated in Fig.~\ref{fig:teaser}, given a source 4D Gaussian head avatar and a text prompt, our method produces diverse stylized characters that maintain rendering quality under unseen poses and expressions. Our method constructs target supervision from a stylized frontal image and a corresponding textured mesh before Gaussian optimization. The image captures detailed target appearance, while the mesh establishes target geometry and provides consistent supervision across viewpoints. We then derive per-Gaussian editability maps that determine the extent to which each Gaussian follows the target geometry and appearance or retains source information. Finally, we formulate an animatability-preserving objective that enables optimization using only a single neutral state without supervision from animated frames.

Our contributions are threefold:
\begin{itemize}
    \item We introduce per-Gaussian editability maps that guide optimization toward the target character by separately weighting target geometry, target
    appearance, and source preservation for each Gaussian.

    \item We formulate an animatability-preserving objective that maintains rendering quality under unseen poses and expressions using only a single neutral state, without animated-frame supervision.

    \item We present Editability Map-Guided Morphing, which transforms 4D Gaussian head avatars into diverse characters, even when changes to facial proportions, overall head shape, and appearance are required.
\end{itemize}

\section{Related Work}

\smallskip
\subsection{4D Gaussian Head Avatars.}
Building on 3DGS~\cite{3DGS}, 4D Gaussian head avatar methods combine explicit anisotropic Gaussian primitives with parametric head models to support detailed rendering and controllable facial animation. GaussianAvatars~\cite{GaussianAvatars} binds each Gaussian to a triangular face of FLAME~\cite{FLAME}, allowing it to follow mesh deformation controlled by
pose and expression parameters. Subsequent methods improve rendering fidelity under facial motion using expression-dependent Gaussian attributes, learned deformation fields, or Gaussian blendshapes~\cite{HeadGaS,GaussianHeadAvatar,GaussianBlendshapes,NPGA,TensorialHeadAvatar,HRAvatar,GeoAvatar}. Reconstruction has also been extended to monocular input and full-head coverage~\cite{MonoGaussianAvatar,FATE,GAF,FlashAvatar,GPAvatar,ELITE}. Our method builds on these capabilities and focuses on character stylization of 4D Gaussian head avatars.

\subsection{Diffusion-Based 3D Editing.}
Diffusion-based 3D editing methods use diffusion-edited images as supervision
for modifying reconstructed 3D representations. Instruct-NeRF2NeRF~\cite{InstructNeRF2NeRF} and Instruct-GS2GS~\cite{InstructGS2GS} follow an iterative render-edit-update process that repeatedly uses edited renderings to update the 3D representation. GaussianEditor~\cite{GaussianEditor} further leverages the explicit Gaussian representation to localize and control edits. Another line of work improves consistency among edited views before 3D optimization. DGE~\cite{DGE} jointly edits key views and propagates their features to other viewpoints using epipolar constraints, whereas GaussCtrl~\cite{GaussCtrl} uses depth conditioning and latent alignment. Although multi-view consistency
reduces conflicting supervision across viewpoints, the editing target remains
represented by images rather than a single explicit 3D shape. Our method
instead constructs a textured target mesh before Gaussian optimization,
providing an explicit 3D reference for the target head shape. It further uses
per-Gaussian editability maps to control how strongly each Gaussian follows the target geometry and appearance or retains source information.

\subsection{Animatable Head Avatar Stylization.}
Unlike static 3D editing, animatable head avatar stylization must preserve the target character's appearance and structure across changes in pose
and expression. \deleted{StyleAvatar~\cite{StyleAvatar} fine-tunes a neural volumetric avatar with CLIP guidance~\cite{CLIP} and separately controls
shape and appearance while preserving its animation controls.} \added{Volumetric avatar editing methods use CLIP guidance~\cite{CLIP} to control shape and appearance separately~\cite{StyleAvatar} or combine expression-aware 3D modification fields with segmentation-based loss reweighting~\cite{GeneAvatar}.} AvatarStudio~\cite{AvatarStudio} edits a dynamic full-head NeRF in canonical space using view- and time-aware score distillation and propagates the edit across animation frames. GaussianAvatar-Editor~\cite{GaussianAvatarEditor} extends the iterative render-edit-update process to 4D Gaussian head avatars, handling motion-induced occlusion and improving temporal consistency.
These methods maintain consistent stylization across facial motion through animation-aware guidance and optimization. Our method instead formulates an animatability-preserving objective that maintains rendering quality under unseen poses and expressions while requiring supervision from a single neutral state.

\section{Preliminary}
\begin{figure*}
    \centering
    \includegraphics[width=1.0\linewidth]{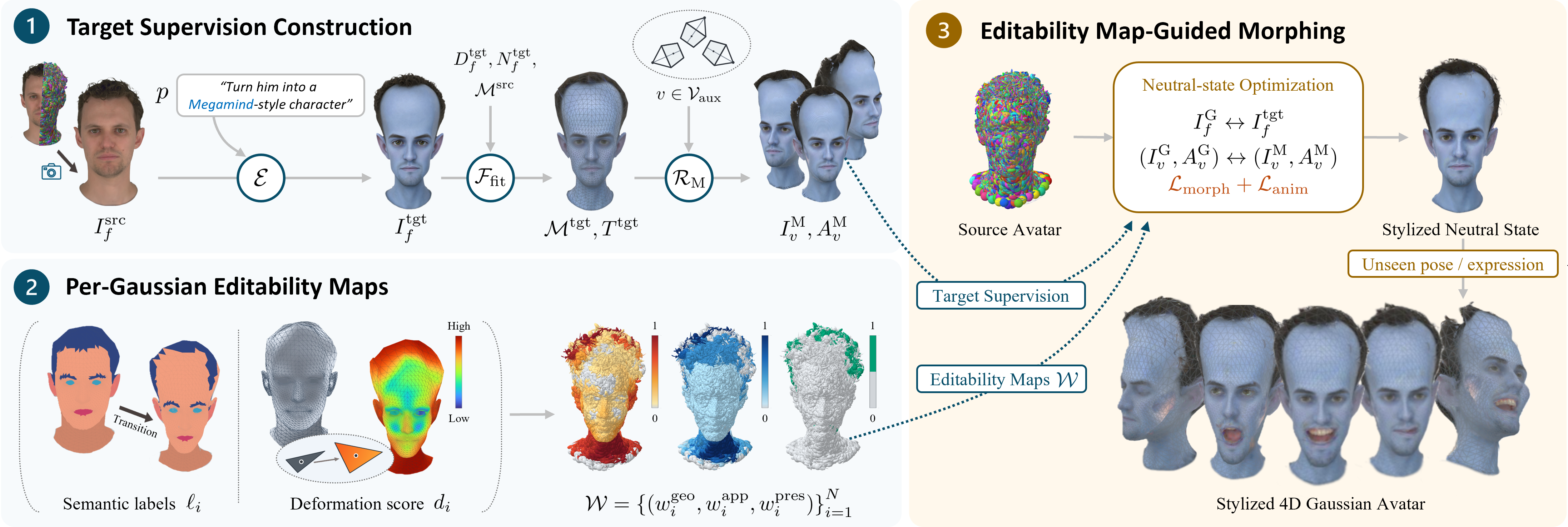}
    \caption{
    Method overview.
    Given a source 4D Gaussian avatar and a text prompt, we construct target
    supervision from a stylized frontal image. Per-Gaussian editability maps
    guide optimization by separately weighting target geometry, target
    appearance, and source preservation. An animatability-preserving
    objective maintains rendering quality under unseen poses and expressions.
    }
    \label{fig:overview}
\end{figure*}

\smallskip
\subsection{Rigged 4D Gaussian Avatars.}
We adopt the triangle-bound representation of
GaussianAvatars~\cite{GaussianAvatars}, where 3D Gaussian
primitives~\cite{3DGS} are attached to a rigged mesh of a parametric head model. Let $\mathcal{M}^{\mathrm{src}}$ denote the source avatar's identity-specific head mesh in its canonical state. Given pose and expression parameters $\boldsymbol{\mu}_t$, the rig deforms
$\mathcal{M}^{\mathrm{src}}$ into the posed mesh $\mathcal{M}^{\mathrm{src}}_t$ at state $t$.

Each Gaussian with index $i$ is defined relative to a triangle of the canonical mesh as
\begin{equation}
    G_i =
    \left(
    \mathbf{p}_i,
    \mathbf{q}_i,
    \mathbf{s}_i,
    o_i,
    \mathbf{c}_i
    \,;\,
    \pi_i
    \right),
\end{equation}
where $\mathbf{p}_i$, $\mathbf{q}_i$, and $\mathbf{s}_i$ denote its position,
rotation, and scale in the coordinate frame of the associated triangle.
The $o_i$ and $\mathbf{c}_i$ denote opacity and color
coefficients, respectively. The triangle association $\pi_i$ identifies the
triangle to which $G_i$ is attached and remains fixed across animation states.

At state $t$, the transformation of the associated triangle maps each Gaussian $G_i$ to its posed Gaussian $G_{i,t}$. The posed Gaussian set is
\begin{equation}
    \mathcal{G}_t
    =
    \left\{
    G_{i,t}
    \right\}_{i=1}^{N},
\end{equation}
where $N$ is the number of Gaussians. All animation states share the same canonical Gaussian parameters and triangle associations.

\section{Method}
\smallskip
As shown in Fig.~\ref{fig:overview}, our method constructs target
supervision from a stylized frontal image and textured target mesh, derives
per-Gaussian editability maps for target geometry, target appearance, and
source preservation, and optimizes the source avatar using these maps and an
animatability-preserving objective.
\subsection{Target Supervision Construction}
\smallskip
\noindent\textbf{Stylized frontal image.}
We first render the source avatar with a neutral pose and expression from a frontal viewpoint, obtaining $I_f^{\mathrm{src}}$. Given a text prompt $p$, an image editing model $\mathcal{E}$ produces the stylized frontal image
\begin{equation}
    I_f^{\mathrm{tgt}}
    =
    \mathcal{E}
    \left(
    I_f^{\mathrm{src}},
    p
    \right).
\end{equation}
The resulting image depicts the target character while retaining the identity and facial configuration of the source rendering.

\smallskip
\noindent\textbf{Textured target mesh.}
We obtain the target mesh and its initial UV texture as
\begin{equation}
    \left(
    \mathcal{M}^{\mathrm{tgt}},
    T_f^{\mathrm{tgt}}
    \right)
    =
    \mathcal{F}_{\mathrm{fit}}
    \left(
    I_f^{\mathrm{tgt}},
    D_f^{\mathrm{tgt}},
    N_f^{\mathrm{tgt}},
    \mathcal{M}^{\mathrm{src}}
    \right),
\end{equation}
where $D_f^{\mathrm{tgt}}$ and $N_f^{\mathrm{tgt}}$ denote the depth and surface-normal maps estimated from $I_f^{\mathrm{tgt}}$, respectively, and $\mathcal{F}_{\mathrm{fit}}$ denotes the single-image parametric head fitting procedure~\cite{VHAP}, initialized from $\mathcal{M}^{\mathrm{src}}$. The fitting procedure preserves the topology and triangle indexing of the source mesh, establishing a one-to-one correspondence between the triangles.

Since $T_f^{\mathrm{tgt}}$ is estimated from the stylized frontal image, it captures the target appearance mainly in front-visible regions. To complete the remaining texture, we render the target mesh with $T_f^{\mathrm{tgt}}$ from a set of auxiliary viewpoints $\mathcal{V}_{\mathrm{aux}}$ around the mesh. For each render, we mask regions not observed in the frontal image. A pretrained diffusion-based image model then inpaints these regions using the
text prompt and stylized frontal image as conditions. The refined images are then projected back to the UV texture and fused across
viewpoints, while the reliable frontal regions remain unchanged. This produces the completed target texture $T^{\mathrm{tgt}}$.

\smallskip
\noindent\textbf{Target supervision.}
We render the completed textured mesh from each auxiliary viewpoint
$v\in\mathcal{V}_{\mathrm{aux}}$:
\begin{equation}
    \left(
    I_v^{\mathrm{M}},
    A_v^{\mathrm{M}}
    \right)
    =
    \mathcal{R}_{\mathrm{M}}
    \left(
    \mathcal{M}^{\mathrm{tgt}},
    T^{\mathrm{tgt}},
    v
    \right),
\end{equation}
where $\mathcal{R}_{\mathrm{M}}$ denotes the mesh renderer, and
$I_v^{\mathrm{M}}$ and $A_v^{\mathrm{M}}$ are the rendered RGB image and
alpha map from the given viewpoint, respectively. Since all auxiliary images are rendered from the same
target mesh, they provide appearance and silhouette supervision consistent
with a single 3D shape. The stylized frontal image, textured target
mesh, and auxiliary renders are used to construct the editability maps and
optimize the Gaussian avatar.

\subsection{Per-Gaussian Editability Maps}
The target supervision defines the desired shape and appearance. The source avatar contains properties that should be preserved in the stylized character. Applying all equally to every Gaussian does not account for the different updates required to form the desired stylized character. We introduce per-Gaussian editability maps that assign separate weights to target geometry, target appearance, and source preservation.

\smallskip
\noindent\textbf{Source region assignment.}
We first assign each Gaussian the semantic label of its associated source-mesh triangle using $\pi_i$. In rendered images, however, the Gaussian may be classified as belonging to a different semantic region. We therefore render the source avatar from multiple viewpoints and apply a face parsing model~\cite{SegFormer} to each image. The parser produces per-pixel semantic labels, which are transferred to visible Gaussians and aggregated by majority voting across viewpoints. Unobserved Gaussians retain their initial label of source-mesh triangle. We denote the final label of Gaussian $G_i$ by $\ell_i$. 

\smallskip
\noindent\textbf{Source-to-target mesh deformation.}
To measure the source model's local geometry change required to match the target shape, we compare corresponding triangles on the source and target meshes in a shared canonical space. For Gaussian $G_i$, we define the deformation score as
\begin{equation}
    d_i
    =
    \rho
    \left(
    \left\|
    \bar{\mathbf{v}}_{\pi_i}^{\mathrm{tgt}}
    -
    \bar{\mathbf{v}}_{\pi_i}^{\mathrm{src}}
    \right\|_2
    \right),
\end{equation}
where $\bar{\mathbf{v}}_{\pi_i}^{\mathrm{src}}$ and
$\bar{\mathbf{v}}_{\pi_i}^{\mathrm{tgt}}$ denote the centroids of the corresponding triangles on the source and target meshes, respectively. The function $\rho$ clips the lower and upper displacement outliers and linearly maps the remaining range to $[0,1]$. Thus, $d_i$ measures relative deformation, and a larger value contributes to a stronger target-geometry weight for $G_i$.

\smallskip
\noindent\textbf{Editability map construction.}
Given the semantic label $\ell_i$ and deformation score $d_i$ defined above, we construct editability maps for target geometry, target appearance, and source preservation. We first derive three initial masks $m_i^{\mathrm{geo}}$, $m_i^{\mathrm{app}}$, and $m_i^{\mathrm{pres}}$ from $\ell_i$. These masks provide initial per-Gaussian assignments for the three respective roles. The complete label-to-mask assignments are provided in the supplementary material.

Because the initial masks depend only on source semantics, they do not account for regions whose semantic roles change in the target character. We apply the same face parsing model to the stylized frontal image to obtain a per-pixel semantic label for the target character. These target labels are projected onto $\mathcal{M}^{\mathrm{tgt}}$ and transferred to Gaussians through their triangle associations. We compare the transferred target labels with the source label $\ell_i$. When a valid semantic transition is detected, we activate $m_i^{\mathrm{app}}$ and deactivate $m_i^{\mathrm{pres}}$\,, allowing the corresponding Gaussians to follow the target appearance rather than being preserved according to their source labels. 

Using the refined masks and deformation score, we define the per-Gaussian editability weights as
\begin{equation}
\begin{array}{@{}l@{\;}c@{\;}l@{}}
    w_i^{\mathrm{geo}}
    & = &
    m_i^{\mathrm{geo}}
    \cdot d_i,
    \\[3pt]
    w_i^{\mathrm{app}}
    & = &
    m_i^{\mathrm{app}}
    \cdot
    \left[
    \alpha+(1-\alpha)\cdot d_i
    \right],
    \\[3pt]
    w_i^{\mathrm{pres}}
    & = &
    m_i^{\mathrm{pres}}.
\end{array}
\end{equation}
We scale the geometry weight by $d_i$, which measures the local source-to-target shape change. Because appearance can change independently of shape deformation, $\alpha\in(0,1)$ provides a nonzero base appearance weight, while the preservation weight directly follows the refined mask.

Collecting the three weights over all $N$ Gaussians defines the editability maps, jointly denoted by
\begin{equation}
    \mathcal{W}
    =
    \left\{
    \left(
    w_i^{\mathrm{geo}},
    w_i^{\mathrm{app}},
    w_i^{\mathrm{pres}}
    \right)
    \right\}_{i=1}^{N}.
\end{equation}
The maps determine the strengths of target geometry and appearance updates and whether each Gaussian should retain its source parameters during optimization.

\subsection{Editability Map-Guided Morphing}
\begin{figure}[t]
    \centering
    \includegraphics[width=\linewidth]{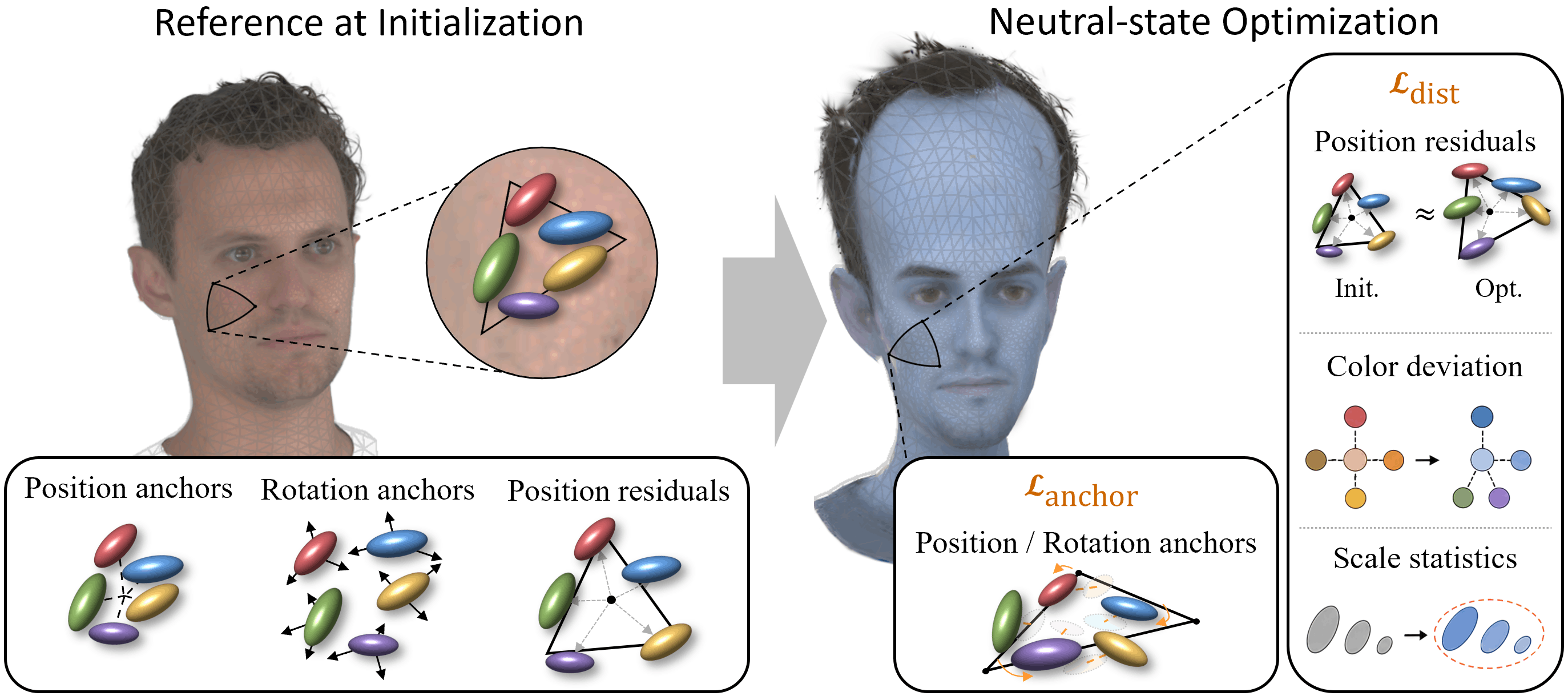}
    \caption{
    Animatability-preserving objective.
    $\mathcal{L}_{\mathrm{anchor}}$ regularizes Gaussian positions and
    rotations relative to their initialization, while
    $\mathcal{L}_{\mathrm{dist}}$ preserves intra-triangle position residuals
    and constrains local color deviations and scale statistics.
    }
    \label{fig:animatability-preserving-objective}
\end{figure}
\begin{figure*}
    \centering
    \includegraphics[width=1\linewidth]{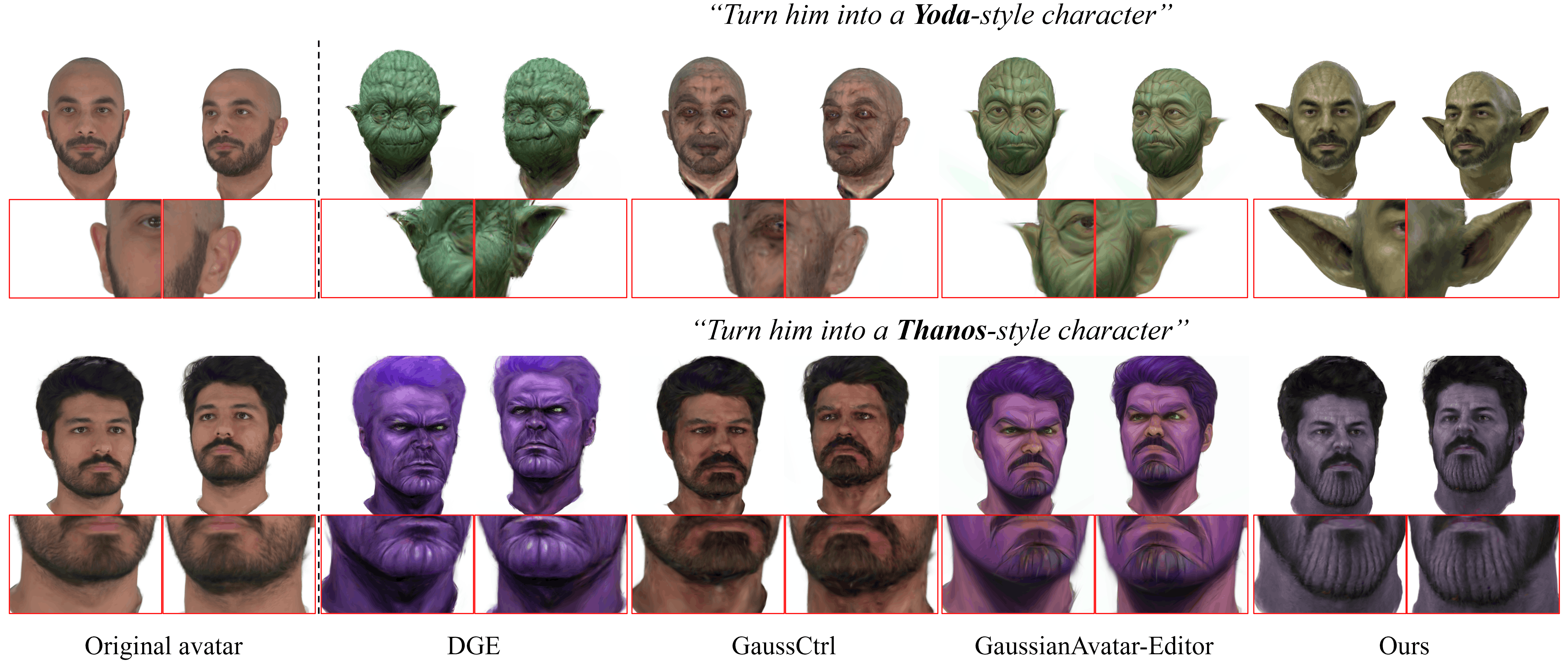}
    \caption{
    Qualitative neutral-state comparison.
    Our method captures the target shape and appearance across unseen views
    while preserving the source identity, whereas the baselines show limited
    geometric adaptation.
    }
    \label{fig:qualitative_comparison}
\end{figure*}
Before optimization, we replace the source mesh's identity shape and static offsets with those of $\mathcal{M}^{\mathrm{tgt}}$, while keeping the deformation model and Gaussian-to-triangle associations fixed. Given the target supervision and editability maps $\mathcal{W}$, we optimize
the source Gaussian avatar using multiple viewpoints of a single neutral pose
and expression. During optimization, $I_f^{\mathrm{G}}$ denotes the frontal
RGB rendering of the current Gaussian avatar, while $I_v^{\mathrm{G}}$ and
$A_v^{\mathrm{G}}$ denote its RGB rendering and alpha map at auxiliary
viewpoint $v$, respectively. Our optimization objective is
\begin{equation}
    \mathcal{L}
    =
    \mathcal{L}_{\mathrm{morph}}
    +
    \mathcal{L}_{\mathrm{anim}},
\end{equation}
where $\mathcal{L}_{\mathrm{morph}}$ transforms the source avatar toward the
target character and $\mathcal{L}_{\mathrm{anim}}$ preserves rendering quality
under unseen poses and expressions.

\smallskip
\noindent\textbf{Target-supervised morphing.}
The target-supervised morphing objective combines geometry and appearance
supervision:
\begin{equation}
    \mathcal{L}_{\mathrm{morph}}
    =
    \mathcal{L}_{\mathrm{geo}}
    +
    \mathcal{L}_{\mathrm{app}}.
\end{equation}

For geometry, we use the triangle association $\pi_i$ to transfer the
source-to-target mesh deformation to each Gaussian $G_i$. The transferred Gaussians retain their source triangle-relative positions and may therefore be misaligned with the target-mesh surface. We initialize only the Gaussians selected for geometry morphing by moving them halfway toward their projections onto the corresponding target-mesh surface. We then optimize the rendered silhouettes of the Gaussian avatar to match those of the target mesh across auxiliary viewpoints:
\begin{equation}
    \mathcal{L}_{\mathrm{geo}}
    =
    \lambda_{\mathrm{sil}}\mathcal{L}_{\mathrm{sil}}
    +
    \lambda_{\mathrm{edge}}\mathcal{L}_{\mathrm{edge}},
\end{equation}
where $\lambda_{\mathrm{sil}}$ and $\lambda_{\mathrm{edge}}$ control the
contributions of the silhouette and edge terms, respectively.
Across auxiliary viewpoints, $\mathcal{L}_{\mathrm{sil}}$ measures the $L_1$ difference between $A_v^{\mathrm{G}}$ and $A_v^{\mathrm{M}}$, while $\mathcal{L}_{\mathrm{edge}}$ measures the $L_1$ difference between their edge maps, computed from the alpha maps using horizontal and vertical finite differences.

For appearance, we combine detailed frontal supervision from the stylized frontal
image with view-consistent supervision from the textured target mesh:
\begin{equation}
    \mathcal{L}_{\mathrm{app}}
    =
    \lambda_{\mathrm{front}}\mathcal{L}_{\mathrm{front}}
    +
    \lambda_{\mathrm{mv}}\mathcal{L}_{\mathrm{mv}},
\end{equation}
where $\lambda_{\mathrm{front}}$ and $\lambda_{\mathrm{mv}}$ control the contributions of the
frontal and multi-view supervision, respectively.
$\mathcal{L}_{\mathrm{front}}$ combines pixel-wise and structural similarity losses, whereas $\mathcal{L}_{\mathrm{mv}}$ combines pixel-wise and image-gradient losses. Their detailed formulations and weights are provided in the supplementary material.

\smallskip
\noindent\textbf{Animatability-preserving objective.}
Although the deformation model remains fixed, optimizing the Gaussians using only neutral-state renderings can degrade rendering quality under unseen poses and expressions. We therefore formulate an animatability-preserving objective without animated-frame supervision, as illustrated in Fig.~\ref{fig:animatability-preserving-objective}:
\begin{equation}
    \mathcal{L}_{\mathrm{anim}}
    =
    \mathcal{L}_{\mathrm{anchor}}
    +
    \mathcal{L}_{\mathrm{dist}}.
\end{equation}

The local-anchor term $\mathcal{L}_{\mathrm{anchor}}$ keeps each Gaussian's
position and rotation close to their initialization. We apply a weaker anchor
to Gaussians with larger $w_i^{\mathrm{geo}}$, allowing them to change as
needed to follow the target geometry. The local-distribution term $\mathcal{L}_{\mathrm{dist}}$ preserves intra-triangle residuals and bounds local color deviations without anchoring absolute colors. It further regularizes scale using source-derived statistics to prevent excessive growth. Detailed formulations and weights are provided in the supplementary material.

\smallskip
\noindent\textbf{Editability map-guided gradient modulation.}
The image-space morphing objective $\mathcal{L}_{\mathrm{morph}}$ propagates
each rendering error to multiple Gaussians contributing to the same pixel.
We therefore apply the editability maps directly to per-Gaussian gradients
after backpropagation \added{and before the Adam optimizer step}. Let
$\mathbf{g}_i^{\mathrm{geo}}$ and $\mathbf{g}_i^{\mathrm{app}}$ denote the
\deleted{gradients of the full objective $\mathcal{L}$} \added{accumulated gradients} with respect to
$(\mathbf{p}_i,\mathbf{q}_i)$ and $\mathbf{c}_i$, respectively. For
$r\in\{\mathrm{geo},\mathrm{app}\}$, we form a gradient gate $\gamma_i^r$
from $w_i^r$ and $w_i^{\mathrm{pres}}$ and apply \added{it as
$\widetilde{\mathbf{g}}_i^r = \gamma_i^r\mathbf{g}_i^r$.}
The source-preservation weight suppresses both geometry and appearance
gradients, \deleted{with strongly preserved Gaussians receiving no update} \added{setting both to zero for strongly preserved Gaussians}. Scale
gradients are gated separately, permitting expansion in under-covered target
regions and shrinkage of source-only structures. Exact gating functions are
provided in the supplementary material.

\smallskip
\noindent\textbf{Adaptive Gaussian subdivision.}
While morphing can expand local surfaces, increasing Gaussian scale
primarily improves silhouette coverage and does not necessarily recover target detail. We
therefore subdivide unpreserved Gaussians whose renders miss target details
across views into smaller, surface-aligned Gaussians. Regions with greater
expansion or fewer existing Gaussians receive more subdivisions. The new
Gaussians retain their original triangle associations, and optimization
continues.

After morphing, we selectively refine color and increase opacity for Gaussians contributing to regions of the target silhouette that remain under-covered. Detailed subdivision and final refinement procedures are provided in the supplementary material.

\section{Experiments}
\smallskip
\begin{table}[t]
    \centering
    {\small
    \setlength{\tabcolsep}{3pt}
    \begin{tabular*}{\columnwidth}{@{\extracolsep{\fill}}lcccc}
        \toprule
        Method
        & CLIP-S $\uparrow$
        & CLIP-C $\uparrow$
        & StyleID $\uparrow$
        & GCD \\
        \midrule
        DGE
        & 0.254
        & 0.077
        & 0.204
        & 0.492 \\
        GaussCtrl
        & 0.223
        & 0.060
        & \textbf{0.582}
        & 0.621 \\
        GAE
        & 0.259
        & 0.125
        & 0.472
        & 0.462 \\
        \textbf{Ours}
        & \textbf{0.261}
        & \textbf{0.147}
        & 0.524
        & 1.765 \\
        \bottomrule
    \end{tabular*}
    }
    \caption{
    Neutral-state stylization. Metric values are averaged over 14 unseen views.
    }
    \label{tab:main_3d_comparison}
\end{table}
\begin{table}[t]
    \centering
    {\small
    \setlength{\tabcolsep}{2pt}
    \begin{tabular*}{\columnwidth}{@{\extracolsep{\fill}}lccccc}
        \toprule
        Method
        & CLIP-S $\uparrow$
        & CLIP-C $\uparrow$
        & StyleID $\uparrow$
        & GCD
        & \shortstack{Coverage} $\uparrow$ \\
        \midrule
        GAE
        & 0.256
        & 0.118
        & 0.494
        & 0.462
        & 0.959 \\
        \textbf{Ours}
        & \textbf{0.258}
        & \textbf{0.142}
        & \textbf{0.529}
        & 1.765
        & \textbf{0.980} \\
        \bottomrule
    \end{tabular*}
    }
    \caption{
    Animation comparison. Metric values are averaged across all test frames
    and three unseen views.
    }
    \label{tab:animation_comparison}
\end{table}
\begin{figure}
    \centering
    \includegraphics[width=1\linewidth]{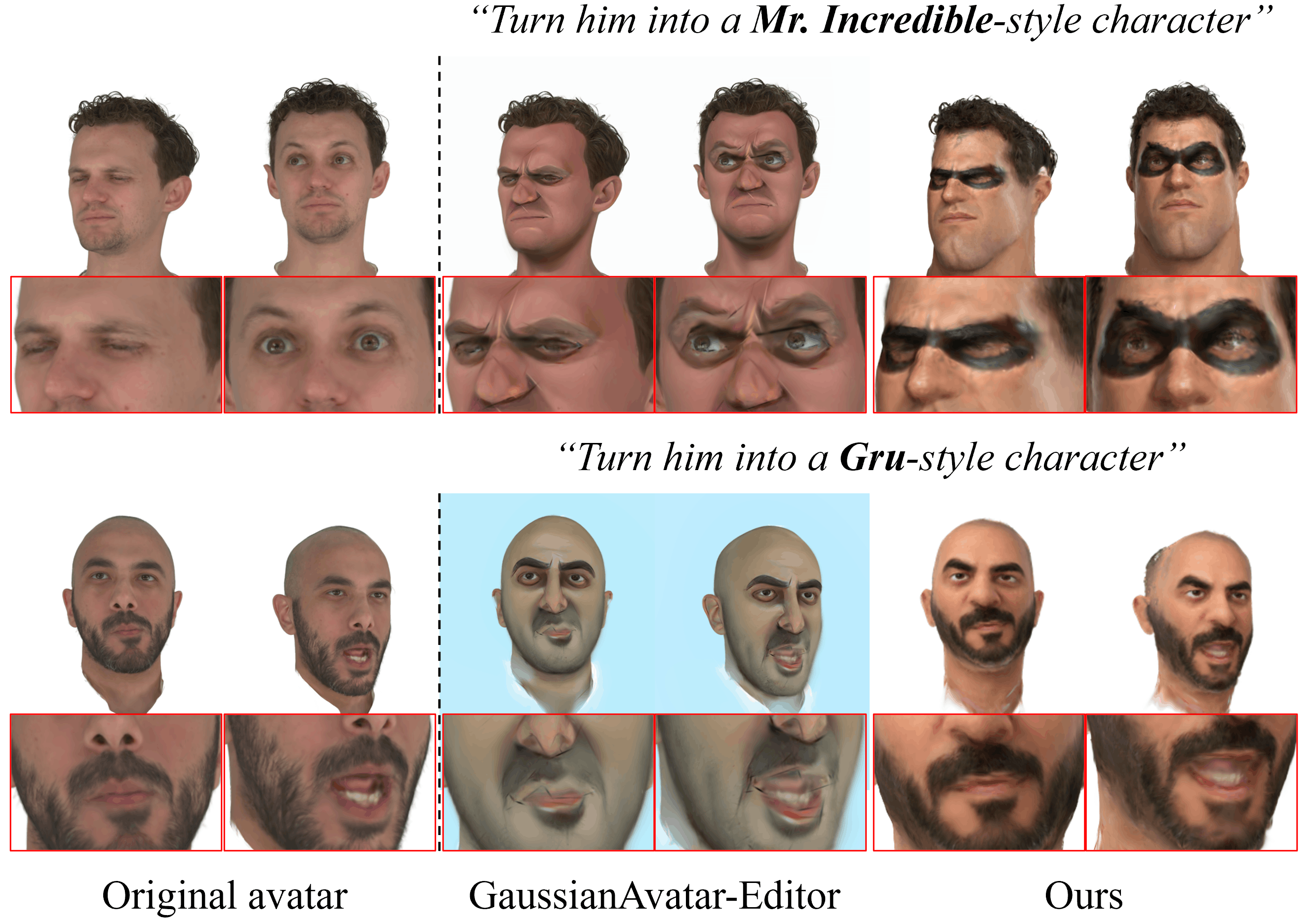}
    \caption{
    Qualitative comparison under unseen poses and expressions.
    Our method maintains the target-character appearance and coherent facial
    details across animation states.
    }
    \label{fig:qualitative_animation}
\end{figure}
\begin{figure*}
    \centering
    \includegraphics[width=1.0\linewidth]{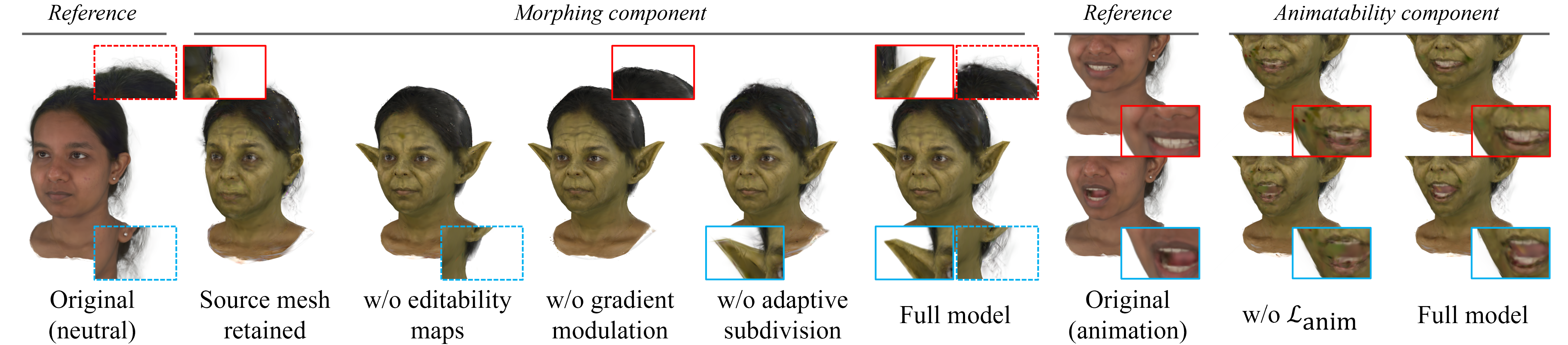}
    \caption{
    Qualitative ablation.
    Retaining the source mesh limits target-shape changes, while removing the
    editability maps or gradient modulation causes the loss of source-specific
    details. Without adaptive subdivision, the expanded ear regions lack fine
    detail. Removing $\mathcal{L}_{\mathrm{anim}}$ produces rendering artifacts
    under unseen poses and expressions.
    }
    \label{fig:qualitative_ablation}
\end{figure*}
\begin{table}[t]
    \centering
    {\small
    \setlength{\tabcolsep}{3pt}
    \begin{tabular*}{\columnwidth}{@{\extracolsep{\fill}}lcccc}
        \toprule
        Setting
        & DGE
        & GaussCtrl
        & GAE
        & Ours \\
        \midrule
        Neutral state
        & \added{2.17}
        & \added{2.40}
        & \added{2.88}
        & \added{\textbf{4.24}} \\
        Animation
        & \multicolumn{2}{c}{\textit{not applicable}}
        & \added{3.66}
        & \added{\textbf{4.12}} \\
        \bottomrule
    \end{tabular*}
    }
    \caption{
    User study. Mean ratings (1--5) from \added{36} participants.
    }
    \label{tab:user_study}
\end{table}
\subsection{Experimental Setup}
\noindent\textbf{Dataset.} We reconstruct 14 animatable 4D Gaussian head avatars from multi-view sequences of the NeRSemble dataset~\cite{NeRSemble} using GaussianAvatars~\cite{GaussianAvatars}. These avatars form the common source set for all evaluated methods. For each avatar, we evaluate 8 target styles, each with two variants, yielding 224 stylization cases. The styles range from appearance-centric edits to geometry-intensive transformations involving substantial changes in facial proportions, head shape, and silhouette. The complete list of target styles is provided in the supplementary material.

\smallskip
\noindent\textbf{Baselines.} We compare against GaussianAvatar-Editor (GAE)~\cite{GaussianAvatarEditor},
a text-driven editing method for 4D Gaussian head avatars. For neutral-state evaluation, we include DGE~\cite{DGE} and GaussCtrl~\cite{GaussCtrl}, two multi-view-consistent 3D Gaussian editing methods. We construct a strict neutral source by retaining each avatar's identity-specific shape while setting all pose- and expression-related FLAME parameters to zero. DGE and GaussCtrl operate on this neutral avatar as a static 3D Gaussian representation. All methods are evaluated in the neutral state, while unseen poses and expressions are evaluated only for the animatable methods GAE and ours.

\smallskip
\noindent\textbf{Metrics.}
We report CLIP-S~\cite{CLIP} for text alignment, CLIP-C for edit-direction
consistency, and StyleID~\cite{StyleID} for source-identity preservation.
Gaussian Chamfer Distance (GCD) is the opacity-weighted symmetric Chamfer distance between canonical source and stylized Gaussian centers, normalized by the source head size; it measures deformation magnitude rather than quality and is reported after
multiplication by $10^2$. Coverage measures the fraction of the posed target
silhouette covered by the rendered Gaussian alpha. Neutral-state image metrics use 14
unseen views, while animation metrics use all frames of each unseen sequence
rendered from three unseen views. GCD is computed once per avatar in canonical space.

\smallskip
\noindent\textbf{Implementation Details.} Each case of our method is performed on a single NVIDIA RTX A5000 GPU. We generate
a stylized frontal image using GPT Image 2.0~\cite{GPTImage2} and fit its target
mesh with VHAP~\cite{VHAP}. Depth and normal priors are estimated using Depth Anything
V2~\cite{DepthAnythingV2} and DSINE~\cite{DSINE}, respectively. We construct target supervision over 17 views---one synthetic frontal view and 16 views defined by the calibrated NeRSemble capture cameras---and use FLUX.2~\cite{FLUX2} to complete texture regions unreliably observed from the stylized frontal image. We use the same settings for all cases; hyperparameters are provided in the supplementary material.

\subsection{Comparison Results}
\smallskip
\noindent\textbf{Neutral-state stylization.}
Table~\ref{tab:main_3d_comparison} and
Fig.~\ref{fig:qualitative_comparison} compare all methods in the neutral
state. Our method achieves the highest CLIP-S and CLIP-C and the
second-highest StyleID. GaussCtrl ranks first in
StyleID but last in both CLIP metrics, suggesting that its identity advantage
is associated with weaker adaptation to the target style. Our GCD is
about $2.8$ times the largest baseline value, indicating
substantially greater canonical geometry changes. Figure~\ref{fig:qualitative_comparison} shows that our
method captures the target shape and appearance across unseen views while
preserving the source identity, whereas the baselines exhibit limited geometric
adaptation. Together, these results show that our method supports substantial
geometry changes toward the target character while maintaining text
alignment, edit-direction consistency, and the source identity.

\smallskip
\noindent\textbf{Animatability under unseen poses and expressions.}
Table~\ref{tab:animation_comparison} and
Fig.~\ref{fig:qualitative_animation} compare GAE and our method on test
animation sequences containing unseen poses and expressions. Our method achieves a GCD approximately $3.8$ times higher than that of GAE, yet obtains a slightly higher CLIP-S, as well as higher CLIP-C and StyleID.
It also achieves higher Coverage, indicating that the stylized Gaussians
continue to cover the posed target-mesh silhouette under deformation.
Figure~\ref{fig:qualitative_animation} shows that our method preserves
the target shape and appearance across the evaluated expressions, with fewer
artifacts around the eyes and mouth than GAE. Using only a single neutral state without animated-frame supervision, our method maintains rendering quality under unseen poses and expressions after substantial geometry changes.

\smallskip
\noindent\textbf{User study.}
We conduct a blind user study with \added{36} participants on \added{24} neutral-state and
\added{24} animated cases, evaluating prompt alignment or motion preservation,
visual consistency, source-identity preservation, and overall satisfaction.
Table~\ref{tab:user_study} shows that our method achieves the highest mean
rating in both settings. Participant-level paired $t$-tests show improvements over all evaluated baselines (all $p<0.001$).
Details are provided in the supplementary material.

\subsection{Ablation Study}
Table~\ref{tab:core_ablation} and
Fig.~\ref{fig:qualitative_ablation} evaluate the morphing components and the
animatability-preserving objective. \added{Additional experiments in the supplementary material
assess how well stylized avatars match the silhouette of
the fitted target mesh, preserve the source avatar's details, and maintain expression fidelity and temporal
consistency during animation.}

\smallskip
\noindent\textbf{Morphing components.}
Retaining the source mesh keeps the facial proportions and silhouette close
to the source, yielding the lowest GCD and failing to capture the target
geometry. Without editability maps, target supervision deforms Gaussians
intended to preserve source content. Without gradient modulation, image-space
gradients still update these Gaussians despite their assigned roles.
Consequently, both variants follow the target geometry too broadly and lose
source-specific content such as hair and fine details
(Fig.~\ref{fig:qualitative_ablation}). Their higher GCD reflects less
selective rather than more accurate deformation. Without adaptive
subdivision, aggregate metric values remain similar, but expanded regions lose fine
detail as Gaussian support becomes sparse. The full model localizes geometry
changes, preserves source content, and recovers detail in expanded regions.

\begin{table}[t]
\centering
{\small
\textit{Morphing components (neutral state)}\par
\setlength{\tabcolsep}{2.5pt}
\begin{tabular*}{\columnwidth}{
@{\extracolsep{\fill}}lcccc}
\toprule
Variant
& CLIP-S $\uparrow$
& CLIP-C $\uparrow$
& StyleID $\uparrow$
& GCD \\
\midrule
source mesh retained
& 0.252 & 0.118 & \textbf{0.529} & 0.642 \\
w/o editability maps
& 0.258 & 0.145 & 0.528 & 1.941 \\
w/o gradient modulation
& 0.258 & 0.143 & 0.522 & 1.775 \\
w/o adaptive subdivision
& \textbf{0.262} & \textbf{0.147} & 0.524 & 1.700 \\
\textbf{Full model}
& 0.261 & \textbf{0.147} & 0.524 & 1.765 \\
\bottomrule
\end{tabular*}

\par\medskip

\textit{Animatability component (unseen poses and expressions)}\par
\setlength{\tabcolsep}{1.5pt}
\begin{tabular*}{\columnwidth}{
@{\extracolsep{\fill}}lccccc}
\toprule
Variant
& CLIP-S $\uparrow$
& CLIP-C $\uparrow$
& StyleID $\uparrow$
& GCD
& Coverage $\uparrow$ \\
\midrule
w/o $\mathcal{L}_{\mathrm{anim}}$
& \textbf{0.259} & 0.135 & 0.500 & 1.910 & \textbf{0.985} \\
\textbf{Full model}
& 0.258 & \textbf{0.142} & \textbf{0.529} & 1.765 & 0.980 \\
\bottomrule
\end{tabular*}
}
\caption{\deleted{Ablation study. The upper block evaluates morphing components in the
neutral state, while the lower block evaluates $\mathcal{L}_{\mathrm{anim}}$
under unseen poses and expressions.} \added{Ablation study of morphing components
(top) and the animatability-preserving objective (bottom).}}
\label{tab:core_ablation}
\end{table}

\smallskip
\noindent\textbf{Animatability-preserving objective.}
Removing $\mathcal{L}_{\mathrm{anim}}$ increases GCD,
indicating larger canonical geometry changes, while reducing CLIP-C and
StyleID. The qualitative results show streaking, color artifacts, and local
holes under unseen poses and expressions. Although Coverage remains high, it measures only silhouette occupancy and therefore does not adequately reflect these rendering artifacts. The full model avoids these artifacts without animated-frame supervision.

\section{Conclusion}
\smallskip
We present \emph{Editability Map-Guided Morphing} for stylizing 4D Gaussian
head avatars. Our method constructs target supervision from a stylized frontal
image and textured target mesh and uses per-Gaussian editability maps to
control target geometry, target appearance, and source preservation. To
preserve animatability, we formulate an objective using a single neutral state
without animated-frame supervision. Quantitative and qualitative results show
substantial, coherent changes to facial proportions, head shape, silhouette,
and appearance across viewpoints while preserving source identity and
maintaining rendering quality under unseen poses and expressions. Ablations
confirm the complementary roles of editability map-guided morphing and
animatability preservation.

\noindent\textbf{Limitations and future work.}
Our method assumes a high-quality source avatar and reliable target
supervision; errors in frontal stylization, mesh fitting, or texture
completion can propagate to the output. \added{It also struggles to generate substantial new hair or fur volume,
which can reduce silhouette fidelity.}
Future work will jointly refine \added{the target image, mesh, and texture}
before Gaussian optimization.

\section*{Acknowledgments}
This work was supported by Institute of Information \& Communications Technology Planning \& Evaluation(IITP) grant funded by the Korea government(MSIT) (No.RS-2024-00439499, Generating Hyper-Realistic to Extremely-stylized Face Avatar with Varied Speech Speed and Context-based Emotional Expression)

\bibliography{refs}

@article{3DGS,
  author    = {Kerbl, Bernhard and Kopanas, Georgios and Leimk{\"u}hler, Thomas and Drettakis, George},
  title     = {3D Gaussian Splatting for Real-Time Radiance Field Rendering},
  journal   = {ACM Transactions on Graphics},
  volume    = {42},
  number    = {4},
  articleno = {139},
  numpages  = {14},
  year      = {2023},
  doi       = {10.1145/3592433},
  url       = {https://doi.org/10.1145/3592433}
}

@article{FLAME,
  author    = {Li, Tianye and Bolkart, Timo and Black, Michael J. and Li, Hao and Romero, Javier},
  title     = {Learning a Model of Facial Shape and Expression from 4D Scans},
  journal   = {ACM Transactions on Graphics},
  volume    = {36},
  number    = {6},
  articleno = {194},
  numpages  = {17},
  year      = {2017},
  doi       = {10.1145/3130800.3130813},
  url       = {https://doi.org/10.1145/3130800.3130813}
}

@inproceedings{GaussianAvatars,
    author    = {Qian, Shenhan and Kirschstein, Tobias and Schoneveld, Liam and Davoli, Davide and Giebenhain, Simon and Nie{\ss}ner, Matthias},
    title     = {GaussianAvatars: Photorealistic Head Avatars with Rigged 3D Gaussians},
    booktitle = {Proceedings of the IEEE/CVF Conference on Computer Vision and Pattern Recognition (CVPR)},
    month     = {June},
    year      = {2024},
    pages     = {20299-20309}
}

@inproceedings{HeadGaS,
  author    = {Dhamo, Helisa and Nie, Yinyu and Moreau, Arthur and Song, Jifei and Shaw, Richard and Zhou, Yiren and P{\'e}rez-Pellitero, Eduardo},
  title     = {HeadGaS: Real-Time Animatable Head Avatars via 3D Gaussian Splatting},
  booktitle = {Computer Vision -- ECCV 2024},
  pages     = {459--476},
  publisher = {Springer Nature Switzerland},
  year      = {2025},
  doi       = {10.1007/978-3-031-72627-9_26},
  url       = {https://doi.org/10.1007/978-3-031-72627-9_26}
}

@inproceedings{GaussianBlendshapes,
  author    = {Ma, Shengjie and Weng, Yanlin and Shao, Tianjia and Zhou, Kun},
  title     = {3D Gaussian Blendshapes for Head Avatar Animation},
  booktitle = {ACM SIGGRAPH 2024 Conference Papers},
  articleno = {60},
  numpages  = {10},
  year      = {2024},
  doi       = {10.1145/3641519.3657462},
  url       = {https://doi.org/10.1145/3641519.3657462}
}

@inproceedings{HeadStudio,
  author    = {Zhou, Zhenglin and Ma, Fan and Fan, Hehe and Yang, Zongxin and Yang, Yi},
  title     = {HeadStudio: Text to Animatable Head Avatars with 3D Gaussian Splatting},
  booktitle = {Computer Vision -- ECCV 2024},
  pages     = {145--163},
  publisher = {Springer},
  year      = {2025},
  doi       = {10.1007/978-3-031-73411-3_9},
  url       = {https://doi.org/10.1007/978-3-031-73411-3_9}
}

@article{AvatarStudio,
  author    = {Mendiratta, Mohit and Pan, Xingang and Elgharib, Mohamed A. and Teotia, Kartik and Mallikarjun, B. R. and Tewari, Ayush and Golyanik, Vladislav and Kortylewski, Adam and Theobalt, Christian},
  title     = {AvatarStudio: Text-Driven Editing of 3D Dynamic Human Head Avatars},
  journal   = {ACM Transactions on Graphics},
  volume    = {42},
  number    = {6},
  articleno = {226},
  numpages  = {18},
  year      = {2023},
  doi       = {10.1145/3618368},
  url       = {https://doi.org/10.1145/3618368}
}

@inproceedings{InstructNeRF2NeRF,
  author    = {Haque, Ayaan and Tancik, Matthew and Efros, Alexei A. and Holynski, Aleksander and Kanazawa, Angjoo},
  title     = {Instruct-NeRF2NeRF: Editing 3D Scenes with Instructions},
  booktitle = {Proceedings of the IEEE/CVF International Conference on Computer Vision},
  pages     = {19740--19750},
  year      = {2023},
  doi       = {10.1109/ICCV51070.2023.01808},
  url       = {https://openaccess.thecvf.com/content/ICCV2023/html/Haque_Instruct-NeRF2NeRF_Editing_3D_Scenes_with_Instructions_ICCV_2023_paper.html}
}

@inproceedings{GaussianAvatarEditor,
  author    = {Liu, Xiangyue and Luo, Kunming and Li, Heng and Zhang, Qi and Liu, Yuan and Yi, Li and Tan, Ping},
  title     = {GaussianAvatar-Editor: Photorealistic Animatable Gaussian Head Avatar Editor},
  booktitle = {2025 International Conference on 3D Vision (3DV)},
  pages     = {1124--1133},
  year      = {2025},
  doi       = {10.1109/3DV66043.2025.00108},
  url       = {https://doi.org/10.1109/3DV66043.2025.00108}
}

@inproceedings{DGE,
  author    = {Chen, Minghao and Laina, Iro and Vedaldi, Andrea},
  title     = {DGE: Direct Gaussian 3D Editing by Consistent Multi-view Editing},
  booktitle = {Computer Vision -- ECCV 2024},
  pages     = {74--92},
  publisher = {Springer-Verlag},
  year      = {2024},
  doi       = {10.1007/978-3-031-72904-1_5},
  url       = {https://doi.org/10.1007/978-3-031-72904-1_5}
}

@inproceedings{GaussCtrl,
  author    = {Wu, Jing and Bian, Jia-Wang and Li, Xinghui and Wang, Guangrun and Reid, Ian and Torr, Philip and Prisacariu, Victor Adrian},
  title     = {GaussCtrl: Multi-View Consistent Text-Driven 3D Gaussian Splatting Editing},
  booktitle = {Computer Vision -- ECCV 2024},
  pages     = {55--71},
  publisher = {Springer-Verlag},
  year      = {2024},
  doi       = {10.1007/978-3-031-72630-9_4},
  url       = {https://doi.org/10.1007/978-3-031-72630-9_4}
}

@inproceedings{GAF,
  author    = {Tang, Jiapeng and Davoli, Davide and Kirschstein, Tobias and Schoneveld, Liam and Nie{\ss}ner, Matthias},
  title     = {GAF: Gaussian Avatar Reconstruction from Monocular Videos via Multi-View Diffusion},
  booktitle = {Proceedings of the IEEE/CVF Conference on Computer Vision and Pattern Recognition},
  pages     = {5546--5558},
  year      = {2025},
  doi       = {10.1109/CVPR52734.2025.00521},
  url       = {https://openaccess.thecvf.com/content/CVPR2025/html/Tang_GAF_Gaussian_Avatar_Reconstruction_from_Monocular_Videos_via_Multi-view_Diffusion_CVPR_2025_paper.html}
}

@article{NeRSemble,
  author    = {Kirschstein, Tobias and Qian, Shenhan and Giebenhain, Simon and Walter, Tim and Nie{\ss}ner, Matthias},
  title     = {NeRSemble: Multi-View Radiance Field Reconstruction of Human Heads},
  journal   = {ACM Transactions on Graphics},
  volume    = {42},
  number    = {4},
  articleno = {161},
  numpages  = {14},
  year      = {2023},
  doi       = {10.1145/3592455},
  url       = {https://doi.org/10.1145/3592455}
}

@inproceedings{CLIP,
  author    = {Radford, Alec and Kim, Jong Wook and Hallacy, Chris and Ramesh, Aditya and Goh, Gabriel and Agarwal, Sandhini and Sastry, Girish and Askell, Amanda and Mishkin, Pamela and Clark, Jack and Krueger, Gretchen and Sutskever, Ilya},
  title     = {Learning Transferable Visual Models from Natural Language Supervision},
  booktitle = {Proceedings of the 38th International Conference on Machine Learning},
  volume    = {139},
  pages     = {8748--8763},
  publisher = {PMLR},
  year      = {2021},
  url       = {https://proceedings.mlr.press/v139/radford21a.html}
}

@article{StyleID,
    author = {Yun, Kwan and Lee, Changmin and Jeong, AYeong and Kim, Youngseo and Lee, Seungmi and Noh, Junyong},
    title = {StyleID: A Perception-Aware Dataset and Metric for Stylization-Agnostic Facial Identity Recognition},
    journal   = {ACM Transactions on Graphics},
    volume = {45},
    number = {4},
    articleno = {125},
    numpages = {17},
    year = {2026},
    doi = {10.1145/3811360},
    url = {https://doi.org/10.1145/3811360}
}

@misc{GPTImage2,
  author       = {{OpenAI}},
  title        = {{GPT Image 2}},
  howpublished = {OpenAI API Model Documentation},
  year         = {2026},
  url          = {https://developers.openai.com/api/docs/models/gpt-image-2},
  note         = {Model snapshot: \texttt{gpt-image-2-2026-04-21}; accessed July 6, 2026}
}

@misc{VHAP,
  author = {Qian, Shenhan},
  title  = {VHAP: Versatile Head Alignment with Adaptive Appearance Priors},
  year   = {2024},
  month  = sep,
  doi    = {10.5281/zenodo.14988309},
  url    = {https://github.com/ShenhanQian/VHAP}
}

@inproceedings{DepthAnythingV2,
  author    = {Yang, Lihe and Kang, Bingyi and Huang, Zilong and Zhao, Zhen and Xu, Xiaogang and Feng, Jiashi and Zhao, Hengshuang},
  title     = {Depth Anything V2},
  booktitle = {Advances in Neural Information Processing Systems},
  volume    = {37},
  pages     = {21875--21911},
  year      = {2024},
  doi       = {10.52202/079017-0688},
  url       = {https://proceedings.neurips.cc/paper_files/paper/2024/hash/26cfdcd8fe6fd75cc53e92963a656c58-Abstract-Conference.html}
}

@inproceedings{DSINE,
  author    = {Bae, Gwangbin and Davison, Andrew J.},
  title     = {Rethinking Inductive Biases for Surface Normal Estimation},
  booktitle = {Proceedings of the IEEE/CVF Conference on Computer Vision and Pattern Recognition (CVPR)},
  pages     = {9535--9545},
  year      = {2024},
  url       = {https://openaccess.thecvf.com/content/CVPR2024/html/Bae_Rethinking_Inductive_Biases_for_Surface_Normal_Estimation_CVPR_2024_paper.html}
}

@misc{FLUX2,
  author       = {{Black Forest Labs}},
  title        = {{FLUX.2 [klein] 9B Base}},
  howpublished = {Hugging Face model card},
  year         = {2026},
  url          = {https://huggingface.co/black-forest-labs/FLUX.2-klein-base-9B},
  urldate      = {2026-07-26}
}

@inproceedings{StyleAvatar,
  author    = {P{\'e}rez, Juan C. and Nguyen-Phuoc, Thu and Cao, Chen and Sanakoyeu, Artsiom and Simon, Tomas and Arbel{\'a}ez, Pablo and Ghanem, Bernard and Thabet, Ali and Pumarola, Albert},
  title     = {StyleAvatar: Stylizing Animatable Head Avatars},
  booktitle = {Proceedings of the IEEE/CVF Winter Conference on Applications of Computer Vision (WACV)},
  pages     = {8678--8687},
  year      = {2024},
  doi       = {10.1109/WACV57701.2024.00848},
  url       = {https://openaccess.thecvf.com/content/WACV2024/html/Perez_StyleAvatar_Stylizing_Animatable_Head_Avatars_WACV_2024_paper.html}
}

@inproceedings{GaussianHeadAvatar,
  author    = {Xu, Yuelang and Chen, Benwang and Li, Zhe and Zhang, Hongwen and Wang, Lizhen and Zheng, Zerong and Liu, Yebin},
  title     = {Gaussian Head Avatar: Ultra High-Fidelity Head Avatar via Dynamic Gaussians},
  booktitle = {Proceedings of the IEEE/CVF Conference on Computer Vision and Pattern Recognition (CVPR)},
  pages     = {1931--1941},
  year      = {2024},
  url       = {https://openaccess.thecvf.com/content/CVPR2024/html/Xu_Gaussian_Head_Avatar_Ultra_High-fidelity_Head_Avatar_via_Dynamic_Gaussians_CVPR_2024_paper.html}
}

@inproceedings{NPGA,
  author    = {Giebenhain, Simon and Kirschstein, Tobias and R{\"u}nz, Martin and Agapito, Lourdes and Nie{\ss}ner, Matthias},
  title     = {NPGA: Neural Parametric Gaussian Avatars},
  booktitle = {SIGGRAPH Asia 2024 Conference Papers},
  articleno = {127},
  numpages  = {11},
  year      = {2024},
  doi       = {10.1145/3680528.3687689},
  url       = {https://doi.org/10.1145/3680528.3687689}
}

@inproceedings{MonoGaussianAvatar,
  author    = {Chen, Yufan and Wang, Lizhen and Li, Qijing and Xiao, Hongjiang and Zhang, Shengping and Yao, Hongxun and Liu, Yebin},
  title     = {MonoGaussianAvatar: Monocular Gaussian Point-based Head Avatar},
  booktitle = {ACM SIGGRAPH 2024 Conference Papers},
  articleno = {58},
  numpages  = {9},
  year      = {2024},
  doi       = {10.1145/3641519.3657499},
  url       = {https://doi.org/10.1145/3641519.3657499}
}

@inproceedings{FATE,
  author    = {Zhang, Jiawei and Wu, Zijian and Liang, Zhiyang and Gong, Yicheng and Hu, Dongfang and Yao, Yao and Cao, Xun and Zhu, Hao},
  title     = {FATE: Full-Head Gaussian Avatar with Textural Editing from Monocular Video},
  booktitle = {Proceedings of the IEEE/CVF Conference on Computer Vision and Pattern Recognition (CVPR)},
  pages     = {5535--5545},
  year      = {2025},
  doi       = {10.1109/CVPR52734.2025.00520},
  url       = {https://openaccess.thecvf.com/content/CVPR2025/html/Zhang_FATE_Full-head_Gaussian_Avatar_with_Textural_Editing_from_Monocular_Video_CVPR_2025_paper.html}
}

@misc{InstructGS2GS,
  author       = {Vachha, Cyrus and Haque, Ayaan},
  title        = {Instruct-GS2GS: Editing 3D Gaussian Splats with Instructions},
  year         = {2024},
  url          = {https://instruct-gs2gs.github.io/}
}

@inproceedings{GaussianEditor,
  author    = {Chen, Yiwen and Chen, Zilong and Zhang, Chi and Wang, Feng and Yang, Xiaofeng and Wang, Yikai and Cai, Zhongang and Yang, Lei and Liu, Huaping and Lin, Guosheng},
  title     = {GaussianEditor: Swift and Controllable 3D Editing with Gaussian Splatting},
  booktitle = {Proceedings of the IEEE/CVF Conference on Computer Vision and Pattern Recognition (CVPR)},
  pages     = {21476--21485},
  year      = {2024},
  doi       = {10.1109/CVPR52733.2024.02029},
  url       = {https://openaccess.thecvf.com/content/CVPR2024/html/Chen_GaussianEditor_Swift_and_Controllable_3D_Editing_with_Gaussian_Splatting_CVPR_2024_paper.html}
}

@inproceedings{SegFormer,
  author    = {Xie, Enze and Wang, Wenhai and Yu, Zhiding and Anandkumar, Anima and Alvarez, Jose M. and Luo, Ping},
  title     = {SegFormer: Simple and Efficient Design for Semantic Segmentation with Transformers},
  booktitle = {Advances in Neural Information Processing Systems},
  volume    = {34},
  pages     = {12077--12090},
  year      = {2021},
  url       = {https://proceedings.neurips.cc/paper/2021/hash/64f1f27bf1b4ec22924fd0acb550c235-Abstract.html}
}

@inproceedings{TensorialHeadAvatar,
  author    = {Wang, Yating and Wang, Xuan and Yi, Ran and Fan, Yanbo and Hu, Jichen and Zhu, Jingcheng and Ma, Lizhuang},
  title     = {3D Gaussian Head Avatars with Expressive Dynamic Appearances by Compact Tensorial Representations},
  booktitle = {Proceedings of the IEEE/CVF Conference on Computer Vision and Pattern Recognition (CVPR)},
  pages     = {21117--21126},
  year      = {2025},
  url       = {https://openaccess.thecvf.com/content/CVPR2025/html/Wang_3D_Gaussian_Head_Avatars_with_Expressive_Dynamic_Appearances_by_Compact_CVPR_2025_paper.html}
}

@inproceedings{HRAvatar,
  author    = {Zhang, Dongbin and Liu, Yunfei and Lin, Lijian and Zhu, Ye and Chen, Kangjie and Qin, Minghan and Li, Yu and Wang, Haoqian},
  title     = {HRAvatar: High-Quality and Relightable Gaussian Head Avatar},
  booktitle = {Proceedings of the IEEE/CVF Conference on Computer Vision and Pattern Recognition (CVPR)},
  pages     = {26285--26296},
  year      = {2025},
  doi       = {10.1109/CVPR52734.2025.02448},
  url       = {https://openaccess.thecvf.com/content/CVPR2025/html/Zhang_HRAvatar_High-Quality_and_Relightable_Gaussian_Head_Avatar_CVPR_2025_paper.html}
}

@inproceedings{GeoAvatar,
  author    = {Moon, SeungJun and Lew, Hah Min and Lee, Seungeun and Kang, Ji-Su and Park, Gyeong-Moon},
  title     = {GeoAvatar: Adaptive Geometrical Gaussian Splatting for 3D Head Avatar},
  booktitle = {Proceedings of the IEEE/CVF International Conference on Computer Vision (ICCV)},
  pages     = {12811--12821},
  year      = {2025},
  url       = {https://openaccess.thecvf.com/content/ICCV2025/html/Moon_GeoAvatar_Adaptive_Geometrical_Gaussian_Splatting_for_3D_Head_Avatar_ICCV_2025_paper.html}
}

@inproceedings{FlashAvatar,
  author    = {Xiang, Jun and Gao, Xuan and Guo, Yudong and Zhang, Juyong},
  title     = {FlashAvatar: High-Fidelity Head Avatar with Efficient Gaussian Embedding},
  booktitle = {Proceedings of the IEEE/CVF Conference on Computer Vision and Pattern Recognition (CVPR)},
  pages     = {1802--1812},
  year      = {2024},
  url       = {https://openaccess.thecvf.com/content/CVPR2024/html/Xiang_FlashAvatar_High-fidelity_Head_Avatar_with_Efficient_Gaussian_Embedding_CVPR_2024_paper.html}
}

@inproceedings{GPAvatar,
  author    = {Feng, Wei-Qi and Han, Dong and Zhou, Ze-Kang and Li, Shunkai and Liu, Xiaoqiang and Wan, Pengfei and Zhang, Di and Wang, Miao},
  title     = {GPAvatar: High-Fidelity Head Avatars by Learning Efficient Gaussian Projections},
  booktitle = {Proceedings of the IEEE/CVF Conference on Computer Vision and Pattern Recognition (CVPR)},
  pages     = {250--259},
  year      = {2025},
  doi       = {10.1109/CVPR52734.2025.00032},
  url       = {https://openaccess.thecvf.com/content/CVPR2025/html/Feng_GPAvatar_High-fidelity_Head_Avatars_by_Learning_Efficient_Gaussian_Projections_CVPR_2025_paper.html}
}

@inproceedings{ELITE,
  author    = {Kim, Youwang and Lee, Hyoseok and Park, Subin and Pons-Moll, Gerard and Oh, Tae-Hyun},
  title     = {ELITE: Efficient Gaussian Head Avatar from a Monocular Video via Learned Initialization and Test-Time Generative Adaptation},
  booktitle = {Proceedings of the IEEE/CVF Conference on Computer Vision and Pattern Recognition (CVPR)},
  pages     = {40152--40162},
  year      = {2026},
  url       = {https://openaccess.thecvf.com/content/CVPR2026/html/Youwang_ELITE_Efficient_Gaussian_Head_Avatar_from_a_Monocular_Video_via_CVPR_2026_paper.html}
}

@inproceedings{GeneAvatar,
  author = {Bao, Chong and Zhang, Yinda and Li, Yuan and
            Zhang, Xiyu and Yang, Bangbang and Bao, Hujun and
            Pollefeys, Marc and Zhang, Guofeng and Cui, Zhaopeng},
  title = {{GeneAvatar}: Generic Expression-Aware Volumetric
           Head Avatar Editing from a Single Image},
  booktitle = {Proceedings of the IEEE/CVF Conference on
               Computer Vision and Pattern Recognition},
  pages = {8952--8963},
  year = {2024}
}


\end{document}